\documentclass[reprint,floatfix,superscriptaddress,nofootinbib,amsmath,amssymb,aps,longbibliography]{revtex4-2}
\usepackage[T1]{fontenc}
\usepackage[utf8]{inputenc}
\usepackage{lmodern}
\usepackage{amsmath,amssymb}
\usepackage{physics}
\usepackage{graphicx,booktabs}
\usepackage{enumitem}
\usepackage{xcolor}
\usepackage{placeins}
\usepackage[hidelinks]{hyperref}
\graphicspath{{figures/}}
\setlist[itemize]{leftmargin=*,itemsep=3pt,topsep=5pt}
\begin{document}
\title{Shaping measurement back-action in online quantum reservoir computing}
\author{Laia Domingo}
\affiliation{EigenOrbit Sàrl, Luxembourg}
\author{Olga Tsurkan}
\affiliation{EigenOrbit Sàrl, Luxembourg}
\author{Asel Sagingalieva}
\affiliation{EigenOrbit Sàrl, Luxembourg}

\begin{abstract}
Online quantum reservoir computing processes time series
by retaining information about previous inputs in an evolving
quantum state. However, extracting information through
measurements also changes the state carrying the memory,
potentially reducing the reservoir's performance.
In this work, we introduce a measurement protocol that turns
this back-action into a resource for improving memory.
By applying an outcome-conditioned rotation, we control
the state left after each measurement without changing its
immediate outcome probabilities. This connects phase damping
and amplitude damping through intermediate configurations
that we call \emph{tilted resets}. We derive the resulting quantum channel and its effect on
purity, and introduce a Pauli-spreading measure to understand
how measurement back-action redistributes information while
limiting population forgetting. Across memory capacity, nonlinear
processing, and forecasting tasks, we show that tilted resets
improve performance, particularly with finite shot budgets.
At $10^4$ shots, the best tilted reset achieves approximately
2.5 times the memory capacity of phase damping, while
amplitude damping requires an estimated 4--7 times more
shots to match its performance across the tested tasks. We further investigate the role of reservoir dynamics using
analog and digital quantum reservoirs, and demonstrate the
protocol on a superconducting quantum processor.
Our results establish measurement back-action as an additional
control for improving quantum reservoir performance, opening
a promising direction for hybrid digital-analog architectures
that combine native quantum dynamics with simple
measurement-conditioned operations.
\end{abstract}
\maketitle

\section{Introduction}
\label{sec:introduction}
\begin{figure*}[t]
\centering
\includegraphics[width=\textwidth]{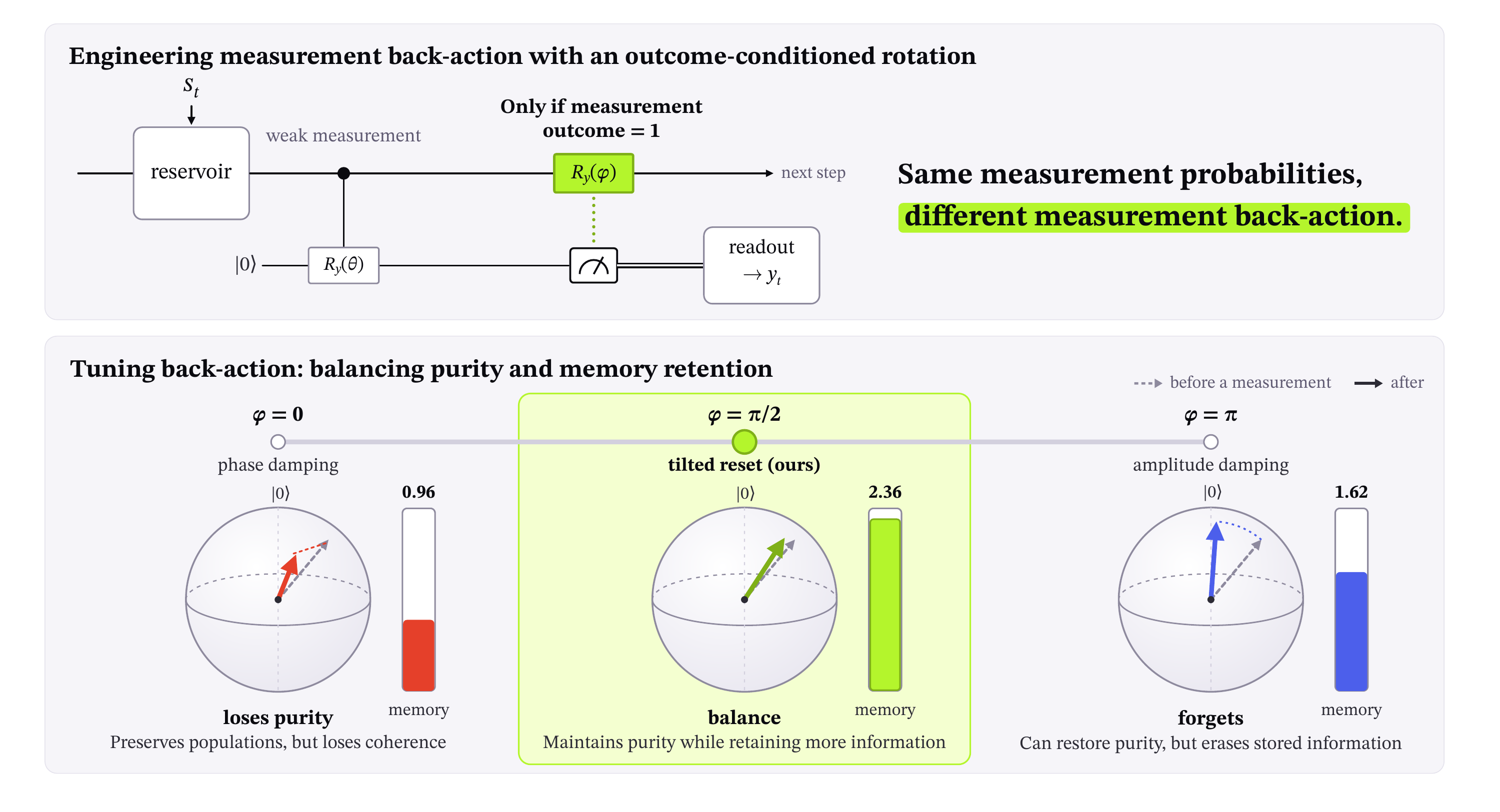}
\caption{\textbf{Our proposed online quantum reservoir computing method.}
At each time step, a new input updates the quantum reservoir,
while measurements on ancilla qubits extract
information for prediction. However, these measurements also
disturb the reservoir state, which stores information about
previous inputs.
 Our protocol adds a rotation $R_y(\varphi)$
to a reservoir qubit when its ancilla measurement gives 1.
The measurement strength $\theta$ controls how much information
is extracted, while $\varphi$ independently controls the state
left behind.
The bottom panel illustrates how varying $\varphi$ connects
phase damping ($\varphi=0$), intermediate \emph{tilted resets},
and amplitude damping ($\varphi=\pi$). The bars show the
short-term memory capacity at $10^4$ shots, with the measurement
strength $\theta$ and evolution time $\tau$ optimized for each
$\varphi$ [Fig.~\ref{fig:main}(a)].}
\label{fig:protocol}
\end{figure*}

Forecasting a time series requires a model to retain
information about previous inputs while processing new ones.
Reservoir computing addresses this challenge by using a fixed
dynamical system to transform the input sequence into nonlinear
features, which are then used by a trained linear regression
model \citep{jaeger2001,maass2004computational,jaeger2004harnessing}.
Since only the linear model is trained, the reservoir itself
can be implemented using a physical system
\citep{vandersande2017photonic,tanaka2019recent,nakajima2020physical}.
Quantum reservoir computing (QRC) extends this idea to quantum
systems, using their evolution to process and retain temporal
information \citep{fujii2017,mujal2021opportunities}.
QRC has been explored using spin systems, bosonic systems,
and quantum circuits
\citep{martinezpena2021,nokkala2021gaussian,govia2021single,domingo2022},
with experimental demonstrations on superconducting and
nuclear-spin hardware
\citep{chen2020temporal,senanian2024microwave,hou2026experimental}.
However, processing a time series with a quantum reservoir
introduces an additional challenge: measurements are needed
to extract information, but they also disturb the quantum
state that must retain memory for the next input.

There are two main ways to obtain successive outputs from a quantum
reservoir. In \emph{offline} QRC, the reservoir is prepared anew for
each output, the input history is replayed up to that point, and the
system is measured at the end. This allows the final state to be
measured without concern for preserving it, but replaying an
increasingly long history is costly. For a sequence of $T$ inputs,
with fixed evolution per input and a fixed shot budget, full-history
replay requires $O(T^2)$ evolution steps in total. In \emph{online}
QRC, the reservoir instead carries its state from one time step
to the next, reducing this cost to $O(T)$ under the same assumptions
\citep{mujal2023}.
However, the reservoir must now be measured repeatedly while
preserving the information needed for future inputs.
One approach is to couple the reservoir qubits to ancilla
qubits and measure them instead. This allows
partial information to be extracted without directly measuring
the reservoir, although its quantum state is still affected
by the measurement. This effect is known as
\emph{measurement back-action} \citep{franceschetto2026backaction}.

A common implementation of this indirect measurement
produces phase damping, which reduces quantum coherence
while leaving the populations of $\ket{0}$ and $\ket{1}$
unchanged. When these measurements are repeated during
reservoir evolution, the local states of the memory qubits
can gradually approach the maximally mixed state.
Information about past inputs may still be present,
but the measured signals become increasingly difficult
to distinguish from statistical noise when only a finite
number of shots is available. Making the measurement
weaker reduces the disturbance, but also reduces the
amount of information extracted. Previous work has
therefore studied how to balance measurement strength
and back-action \citep{franceschetto2026backaction}.

Noise is not always harmful to quantum reservoir computing.
Previous studies, including our own, have shown that amplitude
damping and other noise processes can improve memory and
time-series processing under certain conditions
\citep{domingo2023,kubota2023temporal,sannia2024,monzani2024nonunital}.
More recent work has explored controlled damping and
measurement-induced effects
\citep{ricci2026,morgui2026}, while other approaches
use non-Markovian dynamics \citep{sannia2025memory}
or feedback based on measurement outcomes
\citep{kobayashi2024feedback,monomi2025feedback,murauer2025feedback}
to improve memory. Our work takes a different starting point.
Every measurement has two effects: it extracts information
from the reservoir and changes the quantum state that
must retain memory for future inputs.
We ask whether these two effects can be controlled
independently: \emph{can we change the state left after
a measurement without changing the information we
extract from it?}

Here, we introduce a measurement protocol that controls
these two effects independently (Fig.~\ref{fig:protocol}).
After a weak ancilla measurement, a rotation by an angle
$\varphi$ is applied to the reservoir qubit depending on
the measurement outcome. This angle controls how the
measurement changes the reservoir state without altering
the immediate measurement probabilities for a fixed
incoming state. The protocol connects phase damping
($\varphi=0$) and amplitude damping ($\varphi=\pi$),
with intermediate configurations that we call
\emph{tilted resets}.

The amplitude-damping limit corresponds to the monitoring
scheme of Morgu{\'i}-Sancho et al.~\citep{morgui2026},
while Ricci et al.~\citep{ricci2026} explored controlled
damping after projective measurements.
Our approach instead allows measurement strength and
back-action to be tuned independently.
Unlike feedback-based QRC
\citep{kobayashi2024feedback,monomi2025feedback,murauer2025feedback}
or hybrid schemes that use classical measurement records
\citep{wudarski2024hybrid,settino2024memory},
our protocol can be implemented coherently, without classical processing of the measurement record.
To understand why tilted resets improve performance, we
derive the resulting quantum channel and study its effect
on purity and memory. We also introduce a measure of
Pauli spreading to examine how information is redistributed
between quantum observables. Our results suggest that
tilted resets can maintain higher local purity while
balancing the redistribution of information into coherences
with the loss of stored population information.

We evaluate the protocol on memory, nonlinear processing,
and forecasting tasks using Ising and gate-based reservoirs.
The improvements are particularly clear with limited
measurement shots. At $10^4$ shots, tilted resets achieve
approximately $2.5$ times the memory capacity of phase
damping [Fig.~\ref{fig:main}(a)], while amplitude damping requires an estimated
$4$--$7$ times more shots to reach comparable performance
across the tested tasks (Appendix~\ref{app:tasks}). We also explore how these effects translate to digital quantum reservoirs based on scrambling circuits, and demonstrate the protocol on a
superconducting quantum processor. Our results show that measurement back-action can be
controlled to improve the information retained by an
online quantum reservoir. Because the protocol requires
only a local conditional gate, it is also promising for
hybrid digital-analog architectures that combine native
quantum dynamics with digital measurement control.

\section{Methods}
\label{sec:methods}

In this section, we first introduce the quantum reservoir computing framework used in
this work. We then describe our proposed measurement protocol and
derive the resulting quantum channel, analyzing its effect on the
reservoir state through purity, population forgetting, and Pauli spreading.

\subsection{Quantum reservoir computing}
\label{sec:qrc}

QRC processes a temporal sequence
$\{s_t\}$ using a quantum system whose dynamics remain fixed
throughout the computation
\citep{fujii2017,mujal2021opportunities}.
At each time step, the current input is encoded into the quantum
system, which evolves under a fixed unitary $U$, chosen once
from a specified family. Part of the quantum state is retained
between time steps, allowing the reservoir to store information
about previous inputs while processing new ones.
Measurements of the resulting quantum state provide features
for a classical readout, which is the only part of the model
that is trained.

The reservoir features are typically obtained by measuring
local Pauli observables $X$, $Y$, and $Z$, or correlations of these observables between qubits. Their expectation values are estimated from
repeated measurements and combined into a feature vector
$\mathbf{h}_t$, which is used to produce a prediction through
a classical linear regression model. The readout is usually
trained using ridge regression, with regularization parameter
$\alpha$. Depending on the task, the target can be a previous
input (to calculate the memory capacity of the reservoir), a nonlinear function of the input history, or a future
value of the time series. The specific input encoding, reservoir evolution, and measurement protocol used in this work are described in the following subsection.

\subsection{Online quantum reservoir computing}
\label{sec:protocol}

In online QRC, the reservoir processes the input sequence without
restarting its evolution at each time step
\citep{mujal2023,franceschetto2026amplitude}.
In this work, we consider a quantum reservoir with a single input
qubit and several memory qubits. Together, they are referred to as
the reservoir qubits. The full quantum
system also includes ancilla qubits, which are used to perform
indirect measurements of the reservoir. At each time step,
the input qubit is reset and prepared with the new value
$s_t\in[0,1]$, encoded as
\begin{equation}
    \ket{\psi_t}
    = \sqrt{1-s_t}\ket{0}+\sqrt{s_t}\ket{1},\quad \rho_{\mathrm{in}}(s_t)
    = \ket{\psi_t}\bra{\psi_t},
    \label{eq:input-encoding}
\end{equation}
while the memory qubits retain their state from the previous
time step. This online use of amplitude encoding, with the input
qubit reset at every step, follows Ref.~\citep{franceschetto2026amplitude}. The reservoir qubits then evolve together under a
fixed unitary $U$, after which information is extracted through
indirect measurements using the ancillas. The resulting reservoir
state is used to process the next input, while the ancillas
are reset and reused at each time step.

The reservoir evolution can be implemented using either analog
or digital quantum dynamics. In an analog reservoir, the system
evolves under a fixed Hamiltonian $H$ for a time $\tau$, giving
$U=e^{-iH\tau}$, where we set $\hbar=1$. In a digital reservoir,
$U$ is implemented as a fixed sequence of quantum gates, typically
sampled from a chosen family of circuits.

Indirect measurements have been proposed for QRC to extract
information without directly measuring the reservoir qubits
\citep{mujal2023,franceschetto2026backaction,
franceschetto2026amplitude}.
Here, we implement a two-outcome indirect measurement by coupling
each measured reservoir qubit to an ancilla initially prepared in
$\ket{0}$. A controlled rotation $CR_y(\theta)$ is applied, with
the reservoir qubit acting as the control and the ancilla as
the target. The angle $\theta\in[0,\pi]$ determines the measurement
strength. Measuring the ancilla in the computational basis then
produces either outcome $0$ (no click) or outcome $1$ (click). These two outcomes correspond to the following Kraus operators
acting on the reservoir qubit:
\begin{equation}
    \begin{aligned}
        A_0 &= \ket{0}\bra{0}
             + \cos(\theta/2)\ket{1}\bra{1},\\
        A_1 &= \sin(\theta/2)\ket{1}\bra{1}.
    \end{aligned}
    \label{eq:bare-kraus}
\end{equation}
For a qubit in state $\rho$, the probability of obtaining
a click is
\begin{equation}
    P(1) = \operatorname{Tr}(A_1^\dagger A_1\rho)
         = \sin^2(\theta/2)\rho_{11},
    \label{eq:click-probability}
\end{equation}
where $\rho_{11}=\bra{1}\rho\ket{1}$ is the population of
the state $\ket{1}$. Since we do not use the individual ancilla measurement
outcomes from each shot, we describe their effect on
the reservoir by averaging over all possible outcomes,
weighted by their probabilities. This gives the
quantum channel
\begin{equation}
    \mathcal{E}_\theta(\rho)
    = A_0\rho A_0^\dagger + A_1\rho A_1^\dagger.
    \label{eq:bare-channel}
\end{equation}
This channel produces phase damping: the populations in the computational basis remain
unchanged, while the off-diagonal elements are multiplied
by $\cos(\theta/2)$, reducing the coherence of the qubit.

For the full reservoir, $\mathcal{E}_\theta$ denotes the
application of this measurement channel to the measured qubits.
The complete state update at each time step is therefore
\begin{equation}
    \rho_t = \mathcal{E}_\theta\left(
        U\left[
            \rho_{\mathrm{in}}(s_t)\otimes
            \operatorname{Tr}_{\mathrm{in}}(\rho_{t-1})
        \right]U^\dagger
    \right),
    \label{eq:online-update}
\end{equation}
where $\rho_t$ is the reservoir state after measurement,
averaged over the measurement outcomes, and
$\operatorname{Tr}_{\mathrm{in}}$ is the partial trace over the previous input qubit.

Measurements in the $X$, $Y$, and $Z$ bases can be performed
by applying the corresponding basis rotations. In our
experiments, the features are obtained from individual
and joint ancilla-click probabilities, using separate runs
for each measurement basis. The corresponding measurement
channel acts in the selected basis.

The measurement strength $\theta$ introduces a trade-off:
weak measurements (small $\theta$) preserve more coherence but provide
less information at a fixed number of shots, while stronger
measurements (large $\theta$) extract more information at the cost of greater
back-action. Previous work has shown that an intermediate
measurement strength can improve QRC performance
\citep{franceschetto2026backaction}. In the following subsection, we introduce an additional
degree of control over measurement back-action, allowing
us to change the state left after measurement without
altering its immediate outcome probabilities.

\subsection{Our proposed online reservoir protocol}
\label{sec:reset}

Our protocol modifies the indirect measurement described above
by applying a rotation $R_y(\varphi)$ to a reservoir qubit
whenever its ancilla gives outcome 1 (a click), as illustrated
in Fig.~\ref{fig:protocol}. The input encoding, reservoir
evolution, and measurements remain unchanged. Using the
Kraus operators $A_0$ and $A_1$ from
Eq.~\eqref{eq:bare-kraus}, the resulting quantum channel is

\begin{equation}
\mathcal{E}_{\theta,\varphi}(\rho)
= A_0\rho A_0^\dagger
+ R_y(\varphi)A_1\rho A_1^\dagger R_y^\dagger(\varphi),
\label{eq:proposed-channel}
\end{equation}

where $R_y(\varphi)=e^{-i\varphi Y/2}$ and
$\varphi\in[0,\pi]$. Because the rotation is unitary,
it does not change the measurement probabilities for
a fixed incoming state
\citep{davies1970,wiseman2009,lloyd2001}.
Thus, $\theta$ controls the measurement strength,
while the reset angle $\varphi$ independently controls the state left
in the reservoir for the next time step.

Since $A_1 \propto \ket{1}\bra{1}$, a click projects
the measured reservoir qubit onto $\ket{1}$. The conditional
rotation then resets the qubit to the state
\begin{equation}
    R_y(\varphi)\ket{1}
    = -\sin(\varphi/2)\ket{0}
    + \cos(\varphi/2)\ket{1},
\end{equation}
independently of its state before measurement.
At $\varphi=0$, the qubit remains in $\ket{1}$ after a click, and we recover
the original phase-damping channel.
At $\varphi=\pi$, a click resets the qubit to $\ket{0}$,
producing amplitude damping
\citep{morgui2026,ricci2026}.
For intermediate angles, the qubit is reset to a coherent superposition of $\ket{0}$ and $\ket{1}$, which we call a
\emph{tilted reset}. These intermediate configurations
can transfer population from $\ket{1}$ to $\ket{0}$  while also generating coherence along the $X$ direction.

The conditional rotation can be implemented through
classical feed-forward \citep{riste2012} or coherently,
using the ancilla as a control before measuring it.
Both implementations produce the same measurement
probabilities and conditional reservoir states, as
shown in Appendix~\ref{app:equivalence}.

We also consider two additional protocols to distinguish
the effects of conditioning and coherence generation.
In the first, which we call the \emph{random flip},
a click triggers an $X$ gate with probability
$\sin^2(\varphi/2)$, reproducing the population transfer
of the tilted reset without generating coherence.
In the second, which we call the \emph{unconditioned
rotation}, $R_y(\varphi)$ is applied after every
measurement, independently of the ancilla outcome.
These comparisons help us identify which properties
of the tilted reset contribute to improved reservoir
performance.

To characterize the resulting back-action, we consider
a qubit with Bloch coordinates
$\rho=(I+xX+yY+zZ)/2$ and define
$p=\sin^2(\theta/2)$. Applying the channel gives

\begin{equation}
\begin{aligned}
x' &= \sqrt{1-p}\,x
      -\frac{p}{2}\sin\varphi\,(1-z),\\
y' &= \sqrt{1-p}\,y,\\
z' &= z+p\sin^2(\varphi/2)(1-z).
\end{aligned}
\label{eq:bloch}
\end{equation}

The measurement reduces the existing $x$ and $y$
components by a factor $\sqrt{1-p}$, while the
conditional rotation introduces two additional effects:
it transfers population from $\ket{1}$ towards $\ket{0}$
and generates coherence in the $x$ direction.
A common way to characterize the channel is through its
non-unitality, which measures how much it changes the
maximally mixed state:

\begin{equation}
\nu=\|\mathcal{E}_{\theta,\varphi}(I)-I\|_{\mathrm{op}}
=p\sin(\varphi/2).
\label{eq:nonunitality}
\end{equation}

However, non-unitality does not tell us how much
information about previous inputs is preserved.
We therefore examine purity, population forgetting,
and Pauli spreading in the following subsections.

So far, we have described measurements in the $Z$ basis. For the
$X$ and $Y$ bases, we first rotate the qubit into the corresponding
basis, apply the same measurement and conditional rotation
$R_y(\varphi)$, and then rotate it back. The quantum channel and
non-unitality above therefore still apply, and so do the expressions
for the purity change, population forgetting, and Pauli spreading
derived in the following subsections. What depends on the basis is
how the measurement interacts with the reservoir dynamics, which we
investigate numerically in Sec.~\ref{sec:experiments}.

\subsection{Purification}
\label{sec:purity}

We first examine how the measurement changes the purity
of the qubit, which tells us how far its state remains
from the maximally mixed state.
The purity of a qubit with Bloch coordinates $(x,y,z)$ is

\begin{equation}
    \mathcal{P}(\rho)
    =\operatorname{Tr}(\rho^2)
    =\frac12(1+x^2+y^2+z^2),
    \label{eq:purity}
\end{equation}

which ranges from $1/2$ for the maximally mixed state to
$1$ for a pure state. As the qubit approaches the maximally mixed state, its
Bloch components approach zero, limiting the magnitude
of input-dependent variations in the reservoir measurements.
With a finite number of shots $N_s$, these variations
may become difficult to distinguish from statistical
fluctuations, which scale as $1/\sqrt{N_s}$.
Tracking purity is therefore important for understanding
how measurement back-action affects the accessibility
of information stored in the reservoir.

Using the Bloch transformation in Eq.~\eqref{eq:bloch},
we derive the change in purity produced by a single
measurement:

\begin{equation}
\begin{aligned}
\Delta\mathcal{P}
&=\mathcal{P}(\rho')-\mathcal{P}(\rho)=\frac12\Big[
    -p(x^2+y^2)\\
&\quad+p(1-z)\big(
    2z\sin^2(\varphi/2)
    -\sqrt{1-p}\,x\sin\varphi
    \big)\\
&\quad+\nu^2(1-z)^2
\Big],
\end{aligned}
\label{eq:purity-change}
\end{equation}

where $\nu$ is the non-unitality
defined in Eq.~\eqref{eq:nonunitality}.

The first term represents the loss of the original
coherences due to measurement and is never positive.
The remaining terms arise from the conditional rotation.
They depend on the incoming state and can compensate
for the coherence loss, allowing the measurement to
increase purity.

For phase damping ($\varphi=0$), these additional
terms vanish, giving
$\Delta\mathcal{P}=-p(x^2+y^2)/2\leq0$.
Therefore, phase damping can only decrease or preserve
purity. Similarly, applying a fixed unitary after every
measurement, independently of its outcome, cannot
increase purity, since unitary transformations preserve
purity. In contrast, an outcome-conditioned rotation can increase
purity, although the result depends on the incoming state
and the rotation angle. Notice that a stronger non-unitality does not
necessarily produce a larger purity increase, since the other terms in
Eq.~\eqref{eq:purity-change} also depend on the incoming
state and the reset angle. In particular, the term
proportional to $-x\sin\varphi$ can favor intermediate
rotation angles, even though non-unitality is maximal
at $\varphi=\pi$ for a fixed measurement strength.

These expressions describe what happens after a single
measurement. In a quantum reservoir, however, qubits
continue to evolve and interact, which also affects
their purity. We therefore track the purity of
individual qubits over time to compare how well the
different measurement protocols preserve it. However, higher purity does not necessarily mean better
memory. For example, repeatedly resetting a qubit can
keep it pure while erasing information about previous
inputs. To understand how well the reservoir retains
information, we therefore study purity together with
population forgetting and Pauli spreading.

\subsection{Population forgetting}
\label{sec:forgetting}

We examine how much information stored in the
qubit populations survives a measurement. From
Eq.~\eqref{eq:bloch}, the original $z$ component is
multiplied by $1-p\sin^2(\varphi/2)$.
We define the corresponding reduction as
\emph{population forgetting}:

\begin{equation}
    F_Z = p\sin^2(\varphi/2).
    \label{eq:forgetting}
\end{equation}

Phase damping preserves the original $z$ component
($F_Z=0$), while amplitude damping reduces it by a
fraction $p$. Tilted resets lie between these two cases.
However, this reduction does not necessarily mean that
the information is lost, since part of it may be
transferred to other Pauli components, as we discuss next.

\subsection{Pauli spreading}
\label{sec:spreading}

Population forgetting measures how much the original
$Z$ component is reduced, but part of this information
may be transferred to other Pauli components.
To study this redistribution, we introduce a measure
of \emph{Pauli spreading}.
Descriptions in the Pauli basis have previously been used to explain when non-unital noise benefits quantum reservoirs \citep{domingo2023} and to interpret quantum extreme learning machines \citep{gross2026pauli}.
Unlike non-unitality, which
only describes how a channel transforms the identity
operator, Pauli spreading considers its effect on all
four Pauli operators $\{I,X,Y,Z\}$. Since these four operators form a basis for any
single-qubit state, we can describe the channel
completely by how it transforms each of them.
For our measurement channel, we obtain

\begin{equation}
\begin{aligned}
\mathcal{E}_{\theta,\varphi}(I)
    &= I-\frac{p}{2}\sin\varphi\,X
       +p\sin^2(\varphi/2)\,Z,\\
\mathcal{E}_{\theta,\varphi}(X)
    &= \sqrt{1-p}\,X,\\
\mathcal{E}_{\theta,\varphi}(Y)
    &= \sqrt{1-p}\,Y,\\
\mathcal{E}_{\theta,\varphi}(Z)
    &= \left[1-p\sin^2(\varphi/2)\right]Z
       +\frac{p}{2}\sin\varphi\,X.
\end{aligned}
\label{eq:pauli-action}
\end{equation}

We see that $X$ and $Y$ are simply reduced in
magnitude, while $I$ and $Z$ can spread into other
Pauli components. The transformation of $I$ describes
the bias introduced by the channel, while the
transformation of $Z$ shows how tilted resets can
transfer information stored in populations into
coherences. To quantify this redistribution, we use the Pauli transfer
matrix,

\begin{equation}
R_{ij}=\frac12\operatorname{Tr}
\left[P_i\mathcal{E}_{\theta,\varphi}(P_j)\right],
\qquad P_i,P_j\in\{I,X,Y,Z\},
\label{eq:ptm}
\end{equation}

which expresses the action of the channel in the Pauli
basis. Each column tells us how one Pauli operator is
transformed into a combination of the others. We want
to measure how many Pauli components contribute to
this transformation, rather than how strongly the
operator is attenuated. For this, we use the participation ratio, a measure
of the effective number of components in a distribution.
We take the squared coefficients $R_{ij}^2$ to measure
the contribution of each component, regardless of its
sign, and normalize them within each column.
The resulting participation number is

\begin{equation}
N_j = \frac{\left(\sum_i R_{ij}^2\right)^2}
{\sum_i R_{ij}^4}.
\label{eq:participation}
\end{equation}

For example, $N_j=1$ when
an operator contributes to only one Pauli component,
and $N_j=2$ when it is equally distributed between two.
For a completely erased operator, we set $N_j=1$
so that erasure does not count as spreading. We then define the average Pauli spreading as

\begin{equation}
\overline{G}_P = \frac14\sum_j(N_j-1),
\label{eq:spreading}
\end{equation}

where subtracting 1 makes the measure zero when
no spreading occurs, and the sum averages over
the four Pauli operators. 
For our channel, phase damping produces no spreading
($\overline{G}_P=0$). Amplitude damping spreads only
the identity component, reflecting its tendency to
drive the qubit towards $\ket{0}$. However, information
stored in the populations ($Z$) is not transferred
to other components. Tilted resets, in contrast,
also transfer part of this population information
into coherences ($X$). Thus, two channels can have
similar values of $\overline{G}_P$ but differ in
whether they redistribute information already
stored in the qubit.

\section{Experimental Setup}
\label{sec:setup}

This section describes the tasks and evaluation procedure used in
our experiments, as well as the reservoir designs and their
implementation on a superconducting quantum processor.

\subsection{Tasks and evaluation}
\label{sec:evaluation}

We consider four tasks to evaluate the memory and temporal
processing capabilities of the reservoirs. For each task,
all reservoir instances and measurement protocols use
the same input sequence.

\begin{itemize}
    \item \textbf{Short-term memory (STM).}
    The input sequence consists of independent samples
    $s_t\sim\mathcal{U}[0,1]$. The objective is to
    reconstruct previous inputs $s_{t-k}$, for delays
    $k=1,\ldots,12$, using the reservoir features at
    time $t$. This task measures how much information
    about past inputs remains accessible in the reservoir.

    \item \textbf{NARMA-10.}
    The tenth-order nonlinear autoregressive moving-average
    (NARMA) task evaluates the ability of the reservoir to
    process nonlinear relationships that depend on previous
    inputs \citep{atiya2000}. The target sequence is
    generated from independent inputs
    $u_t\sim\mathcal{U}[0,0.5]$ according to
    \begin{equation}
        \begin{aligned}
        y_{t+1} ={}& 0.3y_t
        +0.05y_t\sum_{j=0}^{9}y_{t-j}+1.5u_{t-9}u_t+0.1.
        \end{aligned}
        \label{eq:narma10}
    \end{equation}
    We discard the first 200 steps of the generated
    sequence and rescale both the inputs and targets
    to $[0,1]$. The reservoir receives the input
    sequence and is trained to predict the next target
    value.

    \item \textbf{Santa Fe laser.}
    We use the chaotic laser time series from the
    Santa Fe competition data set A
    \citep{weigend1993}. The task consists of forecasting
    the signal from one to six time steps ahead.

    \item \textbf{Respiration.}
    We use the chest-volume signal from the Santa Fe
    data set B, recorded at a sampling frequency of
    2~Hz \citep{rigney1993}. The task is to predict
    the signal one time step ahead.
\end{itemize}

For each task, we use a sequence of 1000 inputs. The recorded
time series are taken from the first 1000 samples of each
dataset and normalized to $[0,1]$ using min--max scaling.
The first 100 reservoir steps are discarded as washout,
and the final six steps are excluded to ensure that all
forecasting targets are available.

We reserve the final 25\% of the remaining data for testing.
The preceding data is divided into 20 consecutive blocks,
four of which are evenly distributed across the sequence and used
for validation. The remaining blocks are used for training.
The classical readout is trained using ridge regression,
with the regularization parameter $\alpha$ selected on the
validation set independently for each target. Once $\alpha$
has been selected, the readout is refitted using both
training and validation data before evaluating its
performance on the test set. 
In the main text, we focus on STM
to understand how the different measurement protocols
affect the information retained by the reservoir.
We also show forecasting results for the Santa Fe
laser series. The complete results for all four
tasks, including comparisons with the classical
models and different shot budgets, are presented
in Appendix~\ref{app:tasks}.

Performance is measured using the coefficient of determination,
$R^2=1-\mathrm{MSE}/\operatorname{Var}(y)$ on
the test data, where MSE is the mean squared error of the
prediction and $\operatorname{Var}(y)$ is the variance of the target. For STM, we report the total memory capacity,

\begin{equation}
    \mathrm{MC}=\sum_{k=1}^{12}\max(0,R_k^2),
    \label{eq:memory-capacity}
\end{equation}

where $R_k^2$ measures how accurately the readout reconstructs
the input from $k$ time steps earlier. For Santa Fe forecasting,
we report the average $R^2$ across the six prediction horizons,
while NARMA-10 and respiration have a single prediction target.
Negative $R^2$ values are clipped to zero when reporting
performance.

We compare the quantum reservoirs with  two classical models,
using the same datasets, training and test splits, and
ridge regression for prediction. The first is an echo-state network \citep{jaeger2001}
with six recurrent nodes, matching the number of qubits
in our main quantum reservoir. Like QRC, it processes
inputs through a fixed dynamical system and trains only
a linear regression model on the resulting features.
Its state evolves as

\begin{equation}
    \mathbf{x}_t=(1-a)\mathbf{x}_{t-1}
    +a\tanh\left(
    W\mathbf{x}_{t-1}+\mathbf{w}_{\mathrm{in}}s_t
    \right),
    \label{eq:esn}
\end{equation}

where $\mathbf{x}_t$ contains the six node values,
$W$ is a random recurrent weight matrix with spectral
radius $\rho$, $\mathbf{w}_{\mathrm{in}}$ contains random
input weights drawn uniformly from $[-\sigma,\sigma]$,
and $a$ controls how quickly the network updates its state.
We select $\rho$, $\sigma$, and $a$ for each task by a
grid search on the validation data, which gives $\rho=0.6$,
$\sigma=0.1$, and $a=1$ for STM; $\rho=1.2$, $\sigma=0.1$, and
$a=0.6$ for NARMA-10; and $\rho=0.3$, $\sigma=3$, and $a=0.6$ for
both forecasting tasks. The test score is averaged over ten random
networks with these parameters.

The second model is a linear delay line, which simply
uses the five most recent input values
$(s_t,s_{t-1},\ldots,s_{t-4})$ as features for linear
regression. Unlike the echo-state network, it does not
transform the inputs or combine them nonlinearly.
It provides a simple reference for how much can be
predicted from recent inputs alone. For the short-term
memory task, it can directly recover inputs from up to
four steps earlier, giving a memory capacity close to 4.

\subsection{Reservoirs and measurements}
\label{sec:features}

We consider two types of quantum reservoirs to investigate
how measurement back-action interacts with different reservoir
dynamics: Ising reservoirs and random quantum circuits.
In both cases, the reservoir evolution is fixed for each
instance and repeated after every input. Unless otherwise
stated, we use six-qubit reservoirs and average the results
over 10 independently sampled instances.

For the analog reservoir, we consider a transverse-field
Ising Hamiltonian,

\begin{equation}
H = \sum_{i<j} J_{ij}Z_iZ_j+h\sum_i X_i,
\label{eq:ising}
\end{equation}
where the couplings are drawn uniformly,
$J_{ij}\sim\mathcal{U}[-J_s/2,J_s/2]$, and the transverse
field is $h=0.1J_s$. The energy scale $J_s$ is drawn once per
reservoir instance from a normal distribution with mean 0.75
and standard deviation 0.1. These parameter choices follow
Ref.~\citep{martinezpena2021}. Between inputs, the reservoir
evolves under $U(\tau)=e^{-iH\tau}$, where $\tau$ is the
evolution time. We also consider
reservoirs with four to eight qubits to examine
how performance changes with system size.

To investigate digital implementations, we consider
two types of circuits. First, we approximate the same
Ising evolution using first-order Trotterization,
with a time step $\Delta t=0.25$. Second, we use
random circuits built from the universal gate set
$\{\mathrm{CNOT},H,T\}$ of controlled-NOT (CNOT), Hadamard and $T$ gates,
denoted as G3 \citep{domingo2022}. The gates and
their target qubits are sampled randomly and the
resulting circuit is kept fixed throughout the
input sequence. We consider circuits with 20 to
2000 gates per input to study the effect of circuit depth.

For each reservoir, we perform separate measurements
in the $X$, $Y$, and $Z$ bases. At every time step,
we extract the probability of obtaining a click
from each ancilla, together with the joint click
probabilities for every pair of ancillas. These
probabilities provide information about local
observables and same-axis two-qubit correlations.
With all six reservoir qubits, including the input qubit,
measured through ancillas, each basis
provides six individual and 15 pairwise features,
giving a total of 63 features. Each measurement basis is evaluated in
a separate reservoir run, and the resulting features
are concatenated for the classical readout.

We first simulate the reservoirs using exact
density-matrix evolution, including measurement
back-action at every time step. We then investigate
the effect of finite measurement resources by
estimating the features with
$N_s\in\{10^4,10^5,10^6\}$ shots per measurement
basis. For the random-circuit
comparison, we extend the shot budget up to $10^8$. In online QRC, a single shot corresponds to one complete
run of the input sequence, with measurement outcomes
recorded at every time step.
We model the finite number of shots by adding independent Gaussian noise of variance $P(1-P)/N_s$ to each exact click probability $P$, and average the test scores over three noise realizations.
Appendix~\ref{app:sampled} checks this model against shot-by-shot simulations of the measurement trajectories.

We explore measurement strengths
$\theta\in\{\pi/8,\pi/4,\ldots,\pi\}$ and reset
angles $\varphi\in\{\pi/8,\pi/4,\ldots,7\pi/8\}$,
together with the phase-damping and amplitude-damping
endpoints. For the Ising reservoirs, we additionally
consider evolution times
$\tau\in\{1,3,10,30,100\}$. Unless a parameter is
explicitly varied in an experiment, its value is
selected using the mean validation performance across
the ten reservoir instances, separately for each
task and shot budget. The selected configuration
is then evaluated on the held-out test data without
further optimization.

Finally, to understand the effect of the different
measurements, we analyze the Pauli spreading
and population forgetting introduced
in Sec.~\ref{sec:methods}, and compare them with the memory capacity. We also follow the local
purity of the memory qubits throughout the reservoir
evolution, allowing us to compare how the different
measurement protocols affect the state retained
between inputs.

\subsection{Hardware experiments}
\label{sec:hardwaremethods}

To demonstrate our protocol on a quantum processor, we performed
experiments on IBM's \texttt{ibm\_marrakesh}, a Heron r2
superconducting processor.
We implemented a six-qubit Ising reservoir with nearest-neighbour
interactions, instead of the all-to-all couplings used in the
numerical simulations, to accommodate the hardware connectivity.
The evolution was implemented using three Trotter steps for
$\tau=3$, corresponding to a time step of $\Delta t=1$.  Due to hardware cost, a single reservoir instance was run for each experimental setting.
This instance was chosen before the hardware run, using validation data only.
Among 60 sampled coupling sets, we kept the 14 without a weak bond
($|J_{i,i+1}|\geq 0.1$ on every bond, since a weak bond effectively cuts the chain)
and selected the one with the highest validation memory for the tilted reset
in noiseless simulations of the hardware configuration at $10^4$ shots.
In all 14 candidates, the tilted reset also had a higher validation memory
than both phase damping and amplitude damping.

As in Ref.~\citep{franceschetto2026amplitude}, the input qubit (qubit 0 of the chain) was measured directly, since it is
re-initialized with each new input. On the heavy-hex lattice
of the processor, only every other qubit of a six-qubit chain
has a free neighbour that can serve as its ancilla. We
therefore measured memory qubits 1, 3, and 5 through ancillas
and left qubits 2 and 4 unmeasured, as in the layout of
Ref.~\citep{franceschetto2026amplitude}. The 4 measured
bits give 10 features per measurement basis (4 individual
and 6 pairwise click probabilities) and 30 features in total.
We compared phase damping, amplitude damping, and our
proposed tilted reset, using the same measurement strength
$\theta=5\pi/8$ and $\varphi=\pi/2$ for the tilted reset. This value was selected with the same validation procedure as in our
simulations, applied to noiseless simulations of the hardware
configuration (nearest-neighbour chain, $\tau=3$, input qubit and
memory qubits 1, 3, and 5 measured, $10^4$ shots), where $\theta=5\pi/8$ was optimal for all three protocols. The conditional rotation was implemented coherently,
using the ancilla as a control before its measurement.

In the online protocol,  the circuit grows with each new
input, making it impractical to run the full 1000-step
sequence in a single circuit due to its depth. We therefore
divided the sequence into three overlapping windows,
with the window length and overlap used in the hardware
experiments of Ref.~\citep{franceschetto2026amplitude}:
steps 0--367, 318--685, and 636--999. Each window was
executed as a separate circuit, starting from a freshly
prepared reservoir state. To reduce the influence of
this initialization, we discarded the first 50 steps
of the second and third windows as washout. Since these
steps were already covered by the preceding window,
combining the remaining measurements gives a continuous
1000-step feature sequence. We then evaluated this
sequence using the same procedure as in the simulations,
including the initial 100-step washout. For each window, we ran all three measurement protocols
in the $X$, $Y$, and $Z$ bases, giving nine circuits per
window and 27 circuits in total, each with $10^4$ shots.

These experimental results were complemented with noisy and noiseless simulations of the same process. For the noisy simulation, we used a FakeMarrakesh backend updated with the device calibration data downloaded on the day of the experiment. From this backend, we constructed an Aer noise model, including gate errors, thermal relaxation during gates and idle periods, and readout and reset errors.
We computed the exact click probabilities of the scheduled circuits by density-matrix simulation and added the shot noise of $10^4$ shots as in the numerical experiments, averaging over five noise realizations.
The noiseless simulation uses the same circuits without device noise.

\section{Results}
\label{sec:experiments}

\subsection{Reset angle and memory}
\label{sec:memoryresults}

\begin{figure*}[t]
\centering
\includegraphics[width=\textwidth]{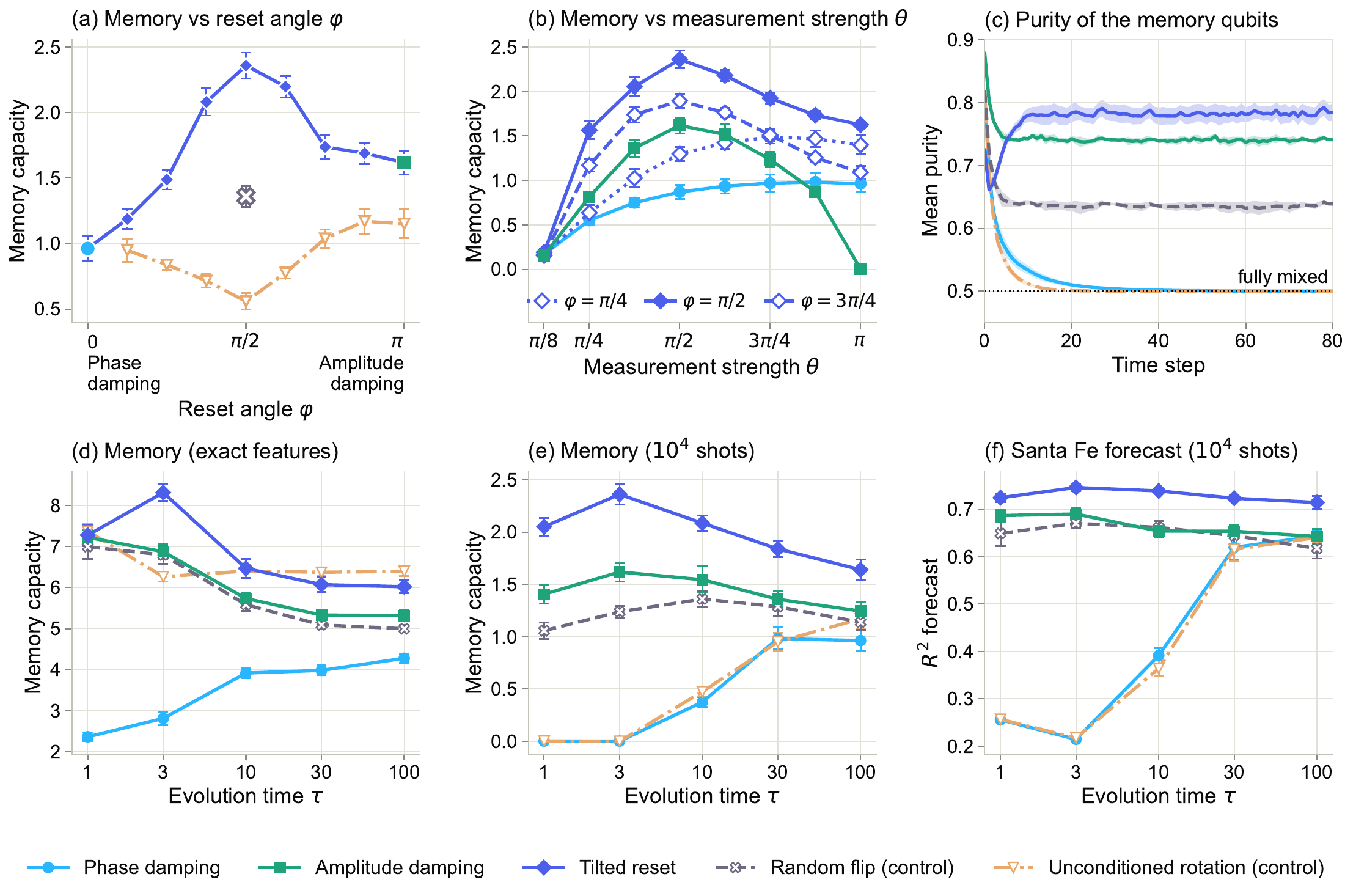}

\caption{
\textbf{Effect of measurement back-action on memory,
forecasting, and purity.}
Panels (a--e) correspond to the short-term memory (STM)
task, while panel (f) corresponds to the Santa Fe
forecasting task.
(a) Memory capacity at $10^4$ shots as a function of
the reset angle $\varphi$, optimizing $\theta$ and
$\tau$ for each angle.
(b) Memory capacity at $10^4$ shots as a function of
measurement strength $\theta$, optimizing $\tau$ for
each reset angle and measurement strength.
(c) Mean local purity of the memory qubits throughout
the input sequence, at $\tau=3$ and $\theta=\pi/2$,
averaged over three measurement bases and three
reservoir instances.
(d--e) Memory capacity using exact features and $10^4$
shots, respectively.
(f) Santa Fe forecasting at $10^4$ shots.
Panels (d--f) show performance as a function of the
reservoir evolution time $\tau$, with measurement
parameters optimized on validation data for each $\tau$.
The random flip and unconditioned rotation protocols
serve as controls in panels (a) and (c--f).
Error bars show one standard error of the mean over ten reservoir
instances; in (c), the shaded bands show it over three instances.
}
\label{fig:main}
\end{figure*}

We first investigate how the proposed conditional rotation
affects the memory capacity of the reservoir. Figure~\ref{fig:main}(e)
shows the results with $10^4$ shots, where the tilted reset
outperforms phase damping, amplitude damping, and the two
control protocols at every tested evolution time $\tau$.
Its memory capacity is highest at $\tau=3$, where
phase damping and the unconditioned rotation retain
no measurable memory.

To understand the role of the reset angle, we vary $\varphi$
while optimizing the measurement strength $\theta$ and
evolution time $\tau$ for each angle
[Fig.~\ref{fig:main}(a)]. The memory capacity depends
strongly on $\varphi$, reaching its maximum of 2.36
at $\varphi=\pi/2$, compared with 0.96 for phase
damping (about 2.5 times more) and 1.62 for amplitude damping.
This is a central result of our work: even when the
measurement strength is optimized, amplitude damping
is not the best possible choice of back-action.
Instead, an intermediate rotation achieves substantially
better memory. 

Importantly, the reset angle $\varphi$ can be controlled
independently of the measurement strength $\theta$.
Figure~\ref{fig:main}(b) shows how the memory capacity
changes with $\theta$ for different fixed reset angles,
optimizing $\tau$ in each case. Intermediate tilted
resets provide an advantage across a broad range of
measurement strengths, with the best tested configuration
at $\theta=\varphi=\pi/2$. The optimal measurement
strength nevertheless depends on the reset angle:
for $\varphi=\pi/4$, the maximum is instead reached
at $\theta=3\pi/4$. The difference is particularly
striking at $\theta=\pi$, where amplitude damping
completely erases the reservoir memory, while
the tilted reset with $\varphi=\pi/2$ still achieves
a memory capacity of approximately 1.63.
This demonstrates that controlling the state left
after measurement can preserve useful information
even when the measurement itself is strong.

The effect of the different measurement protocols
is also reflected in the purity of the reservoir
[Fig.~\ref{fig:main}(c)]. During repeated evolution
and measurement, phase damping drives the local
purity of the memory qubits towards $1/2$, corresponding
to the maximally mixed state. Amplitude damping
maintains a higher purity, but the tilted reset
reaches an even higher stationary value. The
random-flip control provides an intermediate result,
while the unconditioned rotation behaves similarly
to phase damping. These observations are consistent
with our theoretical analysis: the conditional
rotation can counteract the loss of purity during
repeated measurements. However, purity alone does
not explain memory performance, since a channel
can also produce a pure state by erasing the
previously stored information. The advantage of
the tilted reset is therefore its ability to
maintain higher purity while retaining more
useful information from previous inputs.

We also compare the protocols using exact expectation
values, without sampling noise [Fig.~\ref{fig:main}(d)].
The tilted reset still achieves the highest peak
memory capacity, although the differences between
protocols become smaller and the unconditioned
rotation is competitive at some evolution times.
With exact features, even small input-dependent
signals can be used by the classical readout.
In practice, however, these signals must be
estimated from a finite number of measurements,
and sufficiently small variations become difficult
to distinguish from sampling noise. Thus, while
the benefit of the tilted reset is already present
with exact features, it becomes particularly
relevant at realistic finite-shot budgets.

Finally, the improvement is not limited to reconstructing previous
inputs. Figure~\ref{fig:main}(f) shows that the tilted reset also
gives the best forecasts of the Santa Fe laser time series at
$10^4$ shots. The same holds for the other tasks: at this budget,
the tilted reset gives the highest score of the tested measurement protocols on
all four tasks, although the gain is modest for NARMA-10
[Fig.~\ref{fig:tasks}, Appendix~\ref{app:tasks}]. The classical
references remain ahead at this budget: a six-node echo-state network
scores higher than every quantum reservoir on all four tasks, and the
tilted reset reaches it only with $10^5$--$10^6$ shots. We also
investigate the effect of reservoir size in Appendix~\ref{app:size},
showing that larger reservoirs can retain more information but may
require additional shots to access it.

\subsection{Understanding the role of measurement back-action}
\label{sec:interpretation}

To better understand why the tilted reset improves memory,
we first compare it with the two control protocols introduced
in Sec.~\ref{sec:reset}. Applying the same rotation after
every measurement, independently of the ancilla outcome,
reaches a maximum memory capacity of only 1.17 at $10^4$
shots [Fig.~\ref{fig:main}(e)]. Unlike the conditioned protocols, this operation
does not introduce a non-unital measurement channel and
cannot recover purity lost during phase damping. This
suggests that conditioning the rotation on the measurement
outcome is important for maintaining accessible memory.

The other control, the random flip, applies an $X$ gate after a click
with probability $\sin^2(\varphi/2)$, reproducing the population transfer of the tilted reset
without generating coherence. Although this improves
memory compared with phase damping, its maximum capacity
of 1.36 remains below that of the tilted reset. This
suggests that the coherence generated by the conditional
rotation also contributes to the improvement. 

These results, together with the purity measurements in
Fig.~\ref{fig:main}(c), show that the effect of back-action
cannot be explained by purification alone. A measurement
can maintain a relatively pure state while erasing
information about previous inputs. To understand this
balance, we examine the Pauli spreading and population
forgetting introduced in Secs.~\ref{sec:forgetting}
and~\ref{sec:spreading}.

Table~\ref{tab:channels} compares Pauli spreading, population
forgetting, and memory capacity at $10^4$ shots, with the evolution
time fixed at $\tau=3$ and the measurement strength $\theta$
selected on validation for each reset angle.
As the reset angle increases from phase damping, both Pauli
spreading and memory capacity initially improve. However, the
best memory is achieved at the intermediate angle
$\varphi=\pi/2$, while Pauli spreading keeps increasing up to $3\pi/4$. At larger angles, population forgetting
also becomes stronger, and memory performance gradually
decreases towards the amplitude-damping endpoint. These
results suggest that the best performance comes from a
balance between spreading information across different
Pauli components and preserving the information already
stored in the reservoir.

Although amplitude damping and the tilted reset at
$\varphi=\pi/2$ exhibit similar Pauli spreading values,
the origin of this spreading is different. For amplitude
damping, spreading arises solely from the transformation
of the identity operator, reflecting the non-unitality
of the channel. In contrast, tilted resets also transfer
information stored in populations into coherences.
Together with the purity results, this suggests that
tilted resets improve memory by keeping the reservoir
in a purer state while preserving more information
about previous inputs.

\begin{table*}[t]
\centering
\small
\setlength{\tabcolsep}{6pt}
\begin{tabular}{lccccc}
\toprule
Measurement protocol & $\varphi$ & $\theta$
& Pauli spreading $\overline{G}_P$
& Forgetting $F_Z$
& Memory capacity \\
\midrule
Phase damping
& $0$ & $5\pi/8$ & 0.000 & 0.000
& $0.00$ \\

Tilted reset
& $\pi/8$ & $5\pi/8$ & 0.018 & 0.026
& $0.58$ \\

& $\pi/4$ & $5\pi/8$ & 0.072 & 0.101
& $1.33$ \\

& $3\pi/8$ & $\pi/2$ & 0.076 & 0.154
& $2.08$ \\

& $\pi/2$ & $\pi/2$ & 0.119 & 0.250
& $\mathbf{2.36}$ \\

& $5\pi/8$ & $\pi/2$ & 0.149 & 0.346
& $2.20$ \\

& $3\pi/4$ & $\pi/2$ & \textbf{0.153} & 0.427
& $1.89$ \\

& $7\pi/8$ & $\pi/2$ & 0.132 & 0.481
& $1.69$ \\

Amplitude damping
& $\pi$ & $\pi/2$ & 0.118 & 0.500
& $1.62$ \\

\bottomrule
\end{tabular}

\caption{
Pauli spreading, population forgetting, and short-term memory capacity
for different reset angles at $\tau=3$ and $10^4$ shots.
The measurement strength $\theta$ is selected on validation
for each angle. Memory capacities are means over ten reservoir instances
(standard error at most 0.10). Bold values indicate the maximum spreading and memory
capacity, which occur at different reset angles.
}
\label{tab:channels}
\end{table*}

\subsection{Digital vs.\ analog quantum reservoirs}
\label{sec:digital-analog}
\begin{figure*}[t]
\centering
\includegraphics[width=\textwidth]{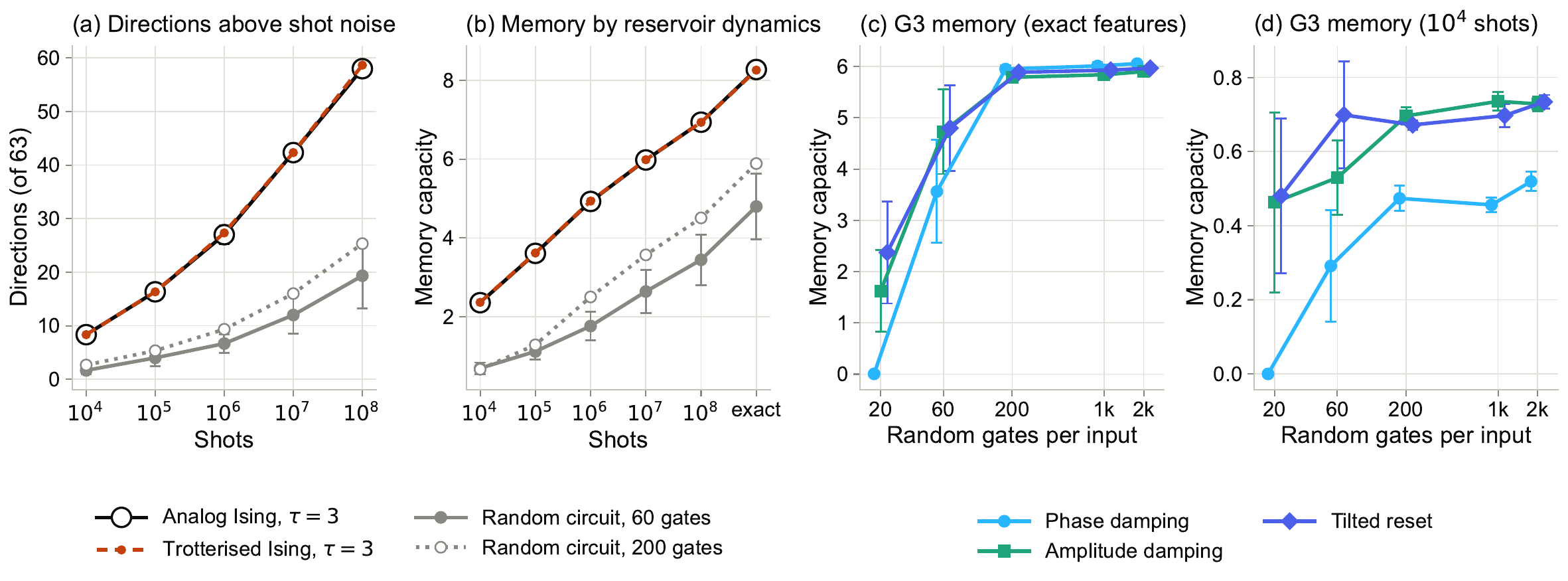}
\caption{\textbf{Digital reservoir dynamics and accessible memory.}
(a) Number of feature directions distinguishable from
shot noise and (b) short-term memory capacity as a function of shot
budget, comparing analog Ising evolution, its digital
Trotter approximation, and random circuits of controlled-NOT, Hadamard
and $T$ gates (labelled G3 in the panels) with 60 and 200 gates. All use the tilted reset ($\varphi=\pi/2$), and the Ising reservoirs
use $\tau=3$. Panel (a) uses $\theta=\pi/2$; in (b--d), $\theta$ is
selected on validation.
(c,d) Short-term memory capacity of random circuits as a function
of circuit depth, using exact features and $10^4$
shots, respectively. The curves compare phase damping,
amplitude damping, and tilted resets.
Error bars show one standard error of the mean over three
reservoir instances in (a) and ten in (b--d).
}
\label{fig:circuits}
\end{figure*}

We next investigate how the reservoir dynamics, known to
strongly influence QRC performance
\citep{martinezpena2021,domingo2022,domingo2024krylov},
affect our results. We first compare analog Ising evolution with its
digital implementation using Trotterization. As shown in
Fig.~\ref{fig:circuits}(b),  both achieve nearly identical memory
capacities of approximately 2.36 at $10^4$ shots, as in
Table~\ref{tab:channels}. In contrast, random G3 circuits achieve
considerably lower memory, about 0.7 for both 60 and 200 gates.
With exact features, the random circuits reach 4.8 and 5.9, compared
with 8.3 for the Ising reservoirs. At $10^4$ shots they keep less than
a third of the Ising memory, but with exact features they keep
60--70\% of it. This shows that the limitation is not the digital
implementation itself, but how the reservoir dynamics
affect the information accessible through measurements.

To understand this difference, Fig.~\ref{fig:circuits}(a)
estimates how many independent feature directions can be
distinguished from shot noise. We construct a matrix containing the
63 exact (infinite-shot) features at each time step, center each feature
and divide it by its single-shot noise level $\sqrt{\overline{P(1-P)}}$,
where $P$ is the corresponding outcome probability and the bar denotes
a time average. After this normalization, $N_{\mathrm{shots}}$ shots add
noise of variance $1/N_{\mathrm{shots}}$ along every direction. We apply
singular value decomposition (SVD) and count the directions whose variance
exceeds $1/N_{\mathrm{shots}}$. At $10^4$ shots, the Ising
reservoir provides about eight resolvable directions (of the 63 measured features),
compared with fewer than three for the random circuits. Even at $10^8$ shots,
the random circuits reach only 19--25 directions, against about 58 for the Ising reservoir.
This is consistent with stronger scrambling distributing
information into more complex correlations, making it
harder to recover through local measurements, in line with
the concentration of local observables reported for
scrambling reservoirs
\citep{xiong2024fundamental,xiong2025scrambling,sannia2025concentration}. Such
reservoirs may therefore require more shots or access
to higher-order observables to recover their stored
information. Importantly, this limitation comes from
the reservoir dynamics and the chosen observables,
rather than from our back-action protocol.

Separately, we investigate whether the tilted reset can
also improve memory in random circuits
[Figs.~\ref{fig:circuits}(c,d)].
The conditioned measurements help most in shallow circuits.
With 20 gates per input, the circuit barely forgets its initial state and phase damping keeps no memory, while amplitude damping and the tilted reset reach 1.6 and 2.4 with exact features.
With 60 gates, the tilted reset also leads at $10^4$ shots (0.70, against 0.53 for amplitude damping and 0.29 for phase damping).
From about 200 gates on, the reservoir dynamics already provide substantial mixing, and the exact-feature memory saturates near 6 for every protocol.
At $10^4$ shots, both conditioned protocols still keep more memory than phase damping (0.67--0.74, against 0.46--0.52), but the tilted reset and amplitude damping then give comparable memory.

\subsection{Demonstration on a superconducting processor}
\label{sec:hardwareresults}
\begin{figure}[htbp]
\centering
\includegraphics[width=\linewidth]{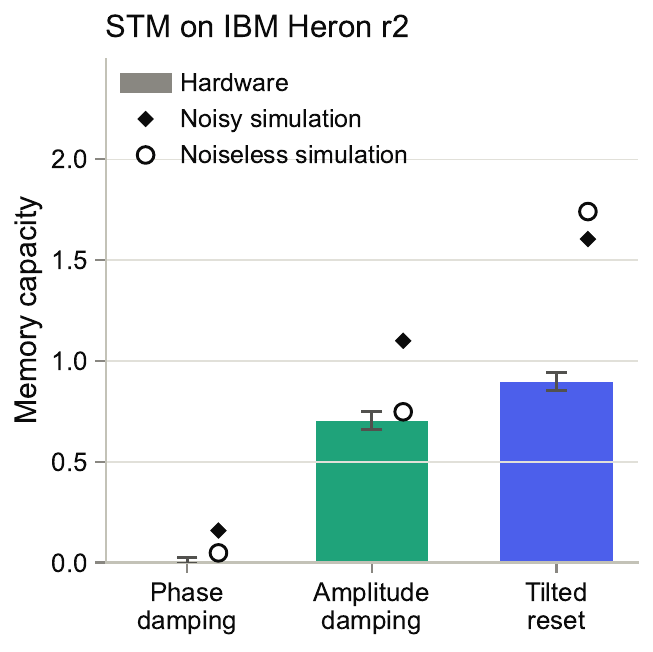}

\caption{\textbf{Short-term memory on superconducting quantum hardware.}
Comparison of phase damping, amplitude damping, and tilted resets
on IBM's \texttt{ibm\_marrakesh} processor at $10^4$ shots.
Bars show the measured memory capacity, while filled diamonds
and open circles represent simulations with and without device
noise, respectively, at the same shot budget.
One reservoir instance, $\tau=3$ in three Trotter steps, $\theta=5\pi/8$ and $\varphi=\pi/2$ for the tilted reset.
Error bars on the bars show the shot-noise standard deviation from 300 bootstrap resamples of the recorded shots; those on the diamonds show the standard deviation over five shot-noise realizations.
}
\label{fig:hardware}
\end{figure}

Finally, we demonstrate our proposed protocol on IBM's
superconducting quantum processor. As shown in
Fig.~\ref{fig:hardware}, the tilted reset achieves the
highest memory capacity of 0.90 at $10^4$ shots, compared
with 0.71 for amplitude damping and almost zero for phase
damping.
To estimate the shot-noise uncertainty of this single run, we resample the recorded shots of every circuit with replacement (300 bootstrap resamples).
The advantage of the tilted reset over amplitude damping is $0.19\pm0.06$, and it is positive in 299 of the 300 resamples.
The absolute hardware performance is nevertheless lower
than predicted by our device noise model. For the same
circuits and shot budget, the calibrated simulation
predicts memory capacities of 1.61 for the tilted reset
and 1.10 for amplitude damping, substantially above the
measured values. One possible explanation is additional disturbance from repeated ancilla measurements and resets, which may
introduce dephasing beyond that captured by the noise
model. However, other effects, including leakage and
time-dependent fluctuations, could also contribute.

Overall, this experiment demonstrates that the tilted
reset can improve accessible memory on a superconducting
quantum processor, even in the presence of hardware
imperfections. Although the results are obtained from
a single reservoir instance, they support
the feasibility of controlling measurement back-action
on real quantum hardware.

\section{Discussion and conclusions}
\label{sec:conclusions}

In this work, we introduced a measurement protocol that allows
us to control the back-action of an online quantum reservoir
independently of the information extracted by the measurement.
By applying an outcome-conditioned rotation, we can tune the
state left in the reservoir without changing the immediate
measurement probabilities. We showed that intermediate
\emph{tilted resets} improve memory capacity and forecasting
performance compared with conventional phase damping and
amplitude damping, particularly when measurements are limited
to a finite number of shots. We also demonstrated the protocol
on a superconducting quantum processor, supporting its
feasibility on current quantum hardware.

Our theoretical and numerical analysis helps explain these
improvements. While phase damping gradually reduces coherence
and amplitude damping can erase information through relaxation,
tilted resets can maintain higher purity while preserving and
redistributing information about previous inputs. We showed
that the best memory is not necessarily achieved by maximizing
purity or Pauli spreading alone, but by balancing the
redistribution of information with population forgetting.
We also found that reservoir dynamics play an important role
in determining how much information remains accessible through
local measurements, independently of the back-action strategy.

A particularly promising direction is the development of
hybrid digital-analog quantum reservoirs. In this architecture,
the quantum system evolves naturally under its native
Hamiltonian, as in analog quantum reservoirs
\citep{senanian2024microwave,hou2026experimental}, without requiring its dynamics to be decomposed
into quantum gates. Simple digital operations around the
measurements can then be used to control back-action and
improve the memory of the reservoir. Our protocol is
particularly suited to this approach, as it introduces
additional control over the reservoir state without
modifying its underlying evolution or the information
extracted by the measurements.

This motivates a broader direction for future work:
the hardware-aware design of quantum reservoirs, where
the reservoir dynamics, measurement strategy, and
conditional operations are optimized together.
Rather than implementing the same reservoir on different
devices, we could design architectures that take advantage
of each platform's native interactions, connectivity,
and available measurement and control operations.
Such an approach could help identify the most effective
reservoir configurations for different quantum hardware
technologies and guide their application to more complex
time-series problems, including energy and market forecasting
\citep{brucke2024benchmarking,domingo2024market}, industrial
process monitoring, and predictive maintenance.

Ultimately, an online reservoir measurement serves two
purposes: extracting information for the current prediction
and leaving a quantum state that retains memory for the
next input. Our results show that these two effects can
be controlled separately. By choosing an intermediate
reset that balances information spreading and forgetting,
we can improve what the reservoir remembers and, in turn,
what we can learn from it at future time steps. 

\section*{Acknowledgements}
\addcontentsline{toc}{section}{Acknowledgements}
We acknowledge the use of IBM Quantum services for this work.
The views expressed are those of the authors and do not reflect the official policy or position of IBM or the IBM Quantum team.

\section*{Data and code availability}
\addcontentsline{toc}{section}{Data and code availability}
The code, results of every numerical experiment, the device calibration file and the raw measurement records of the hardware run are available at \url{https://github.com/eigenorbit/conditional-backaction-qrc}, built on the eigenkit library \url{https://github.com/eigenorbit/eigenkit}.

\phantomsection
\addcontentsline{toc}{section}{References}
\bibliography{references}

\appendix
\setcounter{figure}{0}
\renewcommand{\thefigure}{A\arabic{figure}}
\renewcommand{\theHfigure}{appendix.\arabic{figure}}

\section{Additional tasks and shot budgets}
\label{app:tasks}

\begin{figure*}[t]
\centering
\includegraphics[width=\textwidth]{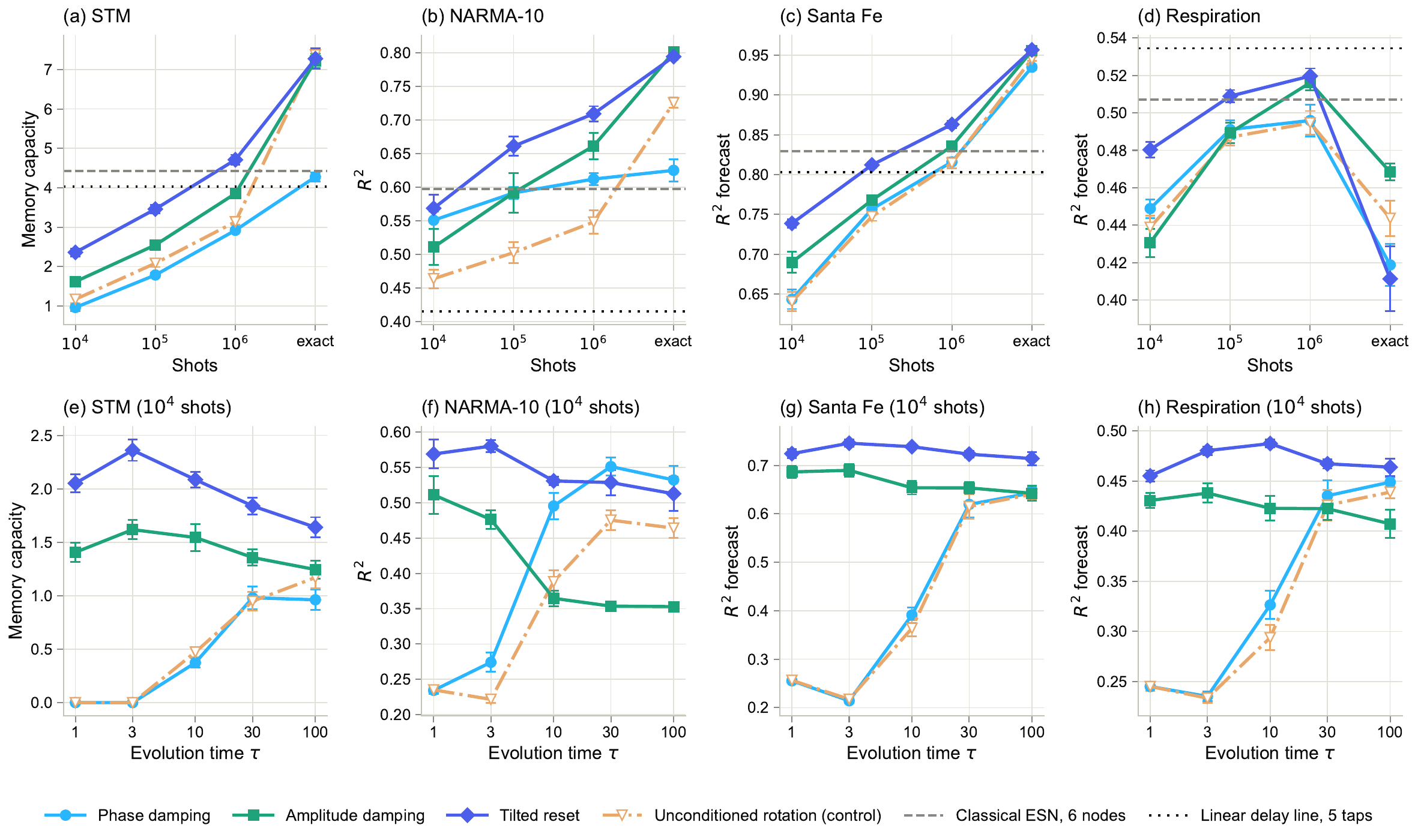}
\caption{\textbf{Task performance across shot budgets and evolution times.}
(a--d) Short-term memory, tenth-order nonlinear autoregressive
moving-average (NARMA-10) task, Santa Fe forecasting, and respiration
forecasting against shot budget, including exact features.
(e--h) The same tasks against evolution time at $10^4$ shots.
Measurement parameters are selected on validation at each budget in the top row
and at each evolution time in the bottom row. Quantum lines show test means
across ten reservoir instances; error bars show one standard error of the mean.
Dashed and dotted lines show a six-node classical echo-state network and a
five-tap linear delay line. Each task uses the score defined in
Section~\ref{sec:evaluation}.}
\label{fig:tasks}
\end{figure*}

Figure~\ref{fig:tasks} extends the main comparison to all four tasks
and measurement budgets. As described in Sec.~\ref{sec:evaluation},
STM tests the reconstruction of 12 delayed inputs
drawn uniformly, while NARMA-10 tests nonlinear
processing with memory using the target sequence of
Eq.~\eqref{eq:narma10}. The two forecasting tasks use the chaotic
laser signal from Santa Fe data set A 
and the chest-volume signal from Santa Fe data set B, respectively
\citep{atiya2000,weigend1993,rigney1993}.
All models follow the washout, data splits,
and readout-training procedure of Sec.~\ref{sec:evaluation}.
We report memory capacity for STM and $R^2$ for the remaining
tasks, averaging over the six horizons for Santa Fe.

Figures~\ref{fig:tasks}(a--d) show performance as the shot
budget increases, including the exact-feature limit, while
panels (e--h) compare evolution times at $10^4$ shots.
At that shot budget, the tilted reset gives the highest mean score
among the tested measurement protocols on all four tasks.
The gain is clearest for STM and the forecasting tasks;
for NARMA-10 it is modest and comparable to phase damping
within the plotted uncertainty.
To quantify the gain, we read off Fig.~\ref{fig:tasks}(a--d) where
the amplitude-damping curve reaches the tilted reset's score at
$10^4$ shots. On every task this happens between $10^4$ and $10^5$
shots, at about 6 times more shots on STM, 5 on NARMA-10, 4 on
Santa Fe and 7 on respiration.

The results also depend on
evolution time: phase damping and the unconditioned rotation
can recover some performance at longer times, but the tilted
reset is more effective at shorter times under finite
sampling. The dashed and dotted references in the figure
correspond to a classical six-node echo-state network and
a five-tap delay line, evaluated on the same data. At
$10^4$ shots, the echo-state network scores higher than all
the quantum reservoir configurations on every task; with $10^5$--$10^6$ shots,
the tilted reset reaches or exceeds it on all four tasks.
These references provide useful context: improved quantum memory does not
imply that the reservoir outperforms every classical
reference on every task.

\section{Register size}
\label{app:size}

We also compare Ising reservoirs with four to eight qubits
to examine whether the benefit of the tilted reset persists
as the register grows. We use the same distribution of Ising
couplings as in the main experiments, without rescaling
their strengths with the number of qubits. Consequently,
each qubit interacts with more qubits as the register grows.
For each size, the measurement strength and evolution time
are selected on validation.

\begin{figure*}[t]
\centering
\includegraphics[width=\textwidth]{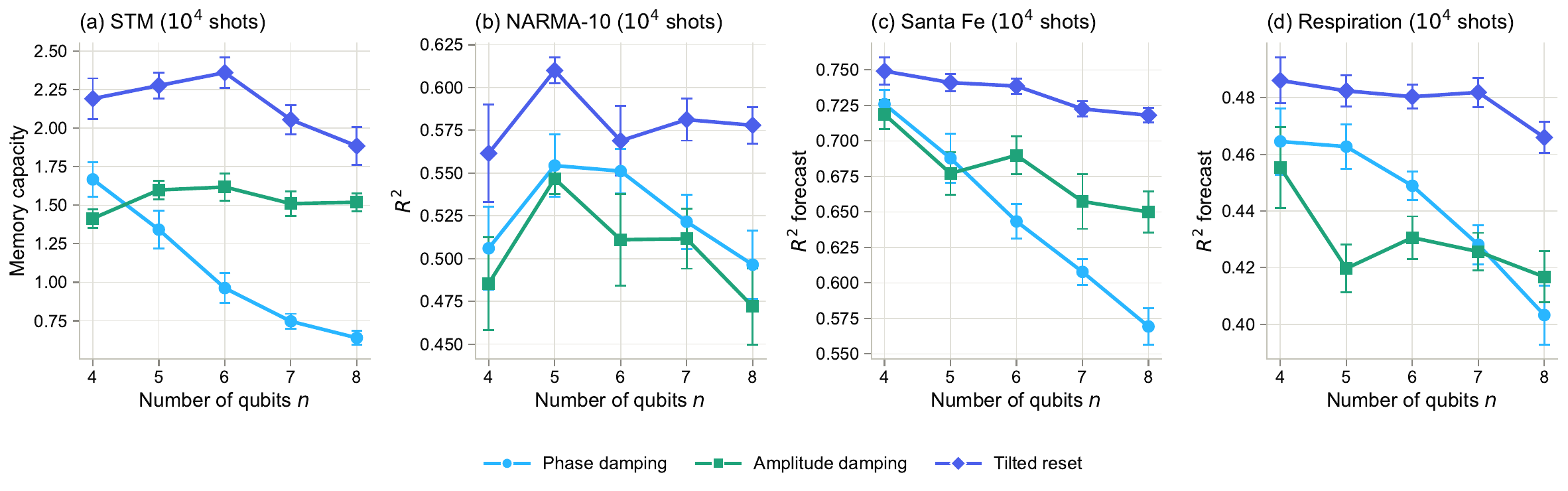}
\caption{\textbf{Register-size dependence at a fixed shot budget.}
Test performance for four to eight qubits at $10^4$ shots:
(a) short-term memory, (b) tenth-order nonlinear autoregressive
moving-average (NARMA-10) task, (c) Santa Fe forecasting, and
(d) respiration forecasting. Curves compare phase damping, amplitude damping,
and the $\varphi=\pi/2$ tilted reset. Measurement strength and evolution time are
selected on validation for each size and measurement protocol. Lines show means over ten
instances and error bars show one standard error of the mean. Couplings are
drawn from the same law without rescaling as the number of neighbours grows.}
\label{fig:size}
\end{figure*}

Figure~\ref{fig:size} shows the results at $10^4$ shots.
The tilted reset achieves the highest
STM capacity among the tested measurement protocols at every qubit
size, but increasing the number of qubits does not
necessarily improve the measured performance. Its STM
capacity peaks at about 2.36 for six qubits and decreases
to about 1.88 for eight. Phase damping shows a stronger
decrease with size, while amplitude damping changes
comparatively little. With exact features, by contrast, the memory capacity
of the outcome-conditioned measurement protocols generally increases with
qubit size. Thus, a larger reservoir can retain more
information without making that information easier to
extract at a fixed shot budget. 

\section{Equivalence of feed-forward and coherent conditional gates}
\label{app:equivalence}

Our conditional rotation can be applied after measuring the
ancilla, using classical feed-forward, or coherently before
measuring it. Here we show that both procedures give the same
outcome probabilities and conditional reservoir states in
the ideal circuit model.

Let $\rho$ be the state of the full reservoir, including
possible correlations between qubits. The ancilla is
initially in $\ket{0}$. After the ancilla--reservoir
coupling, the joint state is

\begin{equation}
    \rho_{\mathrm{read}}=
    \sum_{a,b\in\{0,1\}}
    A_a\rho A_b^\dagger\otimes\ket{a}\bra{b},
    \label{eq:joint-read}
\end{equation}

where $A_a$ acts on the measured reservoir qubit and as
the identity on the others.

For feed-forward, the ancilla is measured first. If the
outcome is $k$, we apply $V_k$, with $V_0=I$ and
$V_1=R_y(\varphi)$. The unnormalized reservoir state is

\begin{equation}
    \widetilde\rho_k^{\mathrm{FF}}
    =V_k A_k\rho A_k^\dagger V_k^\dagger.
    \label{eq:ff-state}
\end{equation}

In the coherent implementation, we instead apply the
controlled gate

\begin{equation}
    C_V=\sum_{k=0}^{1}V_k\otimes\ket{k}\bra{k}
    \label{eq:coherent-control}
\end{equation}

before measuring the ancilla. Projecting onto outcome
$k$ then gives

\begin{equation}
\begin{aligned}
    \widetilde\rho_k^{\mathrm{coh}}
    &=\operatorname{Tr}_a\!\left[
      (I\otimes\ket{k}\bra{k})
      C_V\rho_{\mathrm{read}}C_V^\dagger\right]\\
    &=V_k A_k\rho A_k^\dagger V_k^\dagger
     =\widetilde\rho_k^{\mathrm{FF}}.
\end{aligned}
    \label{eq:coherent-state}
\end{equation}

Because $V_k$ is unitary, the probability of this
outcome is also unchanged:

\begin{equation}
    \Pr(k)=\operatorname{Tr}(\widetilde\rho_k)
    =\operatorname{Tr}(A_k\rho A_k^\dagger).
    \label{eq:branch-probability}
\end{equation}

Thus, both methods produce the same probability and,
after normalization, the same conditional state for
every outcome. The argument also applies to multiple
reservoir--ancilla pairs and preserves their joint
outcome probabilities and conditional states.

\section{Shot-by-shot simulation of the measurement record}
\label{app:sampled}

The finite-shot results of the main text add independent Gaussian noise to every exact click probability (Sec.~\ref{sec:features}).
On a device, however, the individual and joint click rates of a time step are estimated from the same shots, so their errors are correlated, and the conditional rotation acts on the actual outcome of each shot.
To check that the noise model does not change our conclusions, we also simulate every shot as its own measurement trajectory.

Each shot runs the whole input sequence as one pure-state trajectory.
At every time step, the input qubit is reset by a measurement and prepared with the new input, the reservoir evolves under $U$, and each measured qubit undergoes one of the Kraus operators of the measurement, chosen with its probability.
A click leaves the qubit in $\ket{1}$ and triggers the conditional rotation; for the two controls, the operators are those of their own definitions.
The features are the individual and joint click rates averaged over $10^4$ shots.
We use the operating points of Fig.~\ref{fig:main}, with $\theta$ and $\varphi$ selected on validation at $10^4$ shots, on the same ten Ising instances, for STM at $\tau=1$, 3 and 10 and for Santa Fe forecasting at $\tau=3$.

\begin{table*}[t]
\centering
\begin{tabular}{lcccc}
\toprule
Measurement protocol & STM, $\tau=1$ & STM, $\tau=3$ & STM, $\tau=10$ & Santa Fe, $\tau=3$ \\
\midrule
Phase damping & 0.01 / 0.00 & 0.01 / 0.00 & 0.33 / 0.37 & 0.239 / 0.214 \\
Amplitude damping & 1.36 / 1.41 & 1.63 / 1.62 & 1.61 / 1.54 & 0.685 / 0.690 \\
Tilted reset & \textbf{1.99} / \textbf{2.05} & \textbf{2.30} / \textbf{2.36} & \textbf{2.06} / \textbf{2.09} & \textbf{0.727} / \textbf{0.746} \\
Random flip & 1.02 / 1.06 & 1.27 / 1.24 & 1.41 / 1.36 & 0.675 / 0.670 \\
Unconditioned rotation & 0.02 / 0.00 & 0.01 / 0.00 & 0.39 / 0.47 & 0.235 / 0.217 \\
\bottomrule
\end{tabular}
\caption{Test scores at $10^4$ shots from shot-by-shot simulation of the measurement record and from the Gaussian noise model (shot by shot / Gaussian), averaged over ten reservoir instances: memory capacity for the short-term memory (STM) task and mean $R^2$ for Santa Fe forecasting.
Bold marks the best protocol in each column.}
\label{tab:sampled}
\end{table*}

Table~\ref{tab:sampled} compares the two.
The scores agree within 0.08 in memory capacity and 0.03 in $R^2$, with no consistent sign, which is within the spread over instances.
In the shot-by-shot simulation, the tilted reset scores higher than every other protocol in all ten instances at every operating point (Wilcoxon signed-rank test, $p=0.002$ for each comparison).
The conclusions of the main text therefore do not depend on the noise model.

\end{document}